\documentclass[12pt,a4paper]{article} 
\usepackage[margin=1in]{geometry} 
\usepackage{amsfonts,amscd,amssymb, mathtools,mathrsfs, dsfont, bbm,bbding} 
\usepackage[amsmath,amsthm,thmmarks]{ntheorem} 
\usepackage{graphicx,xypic,color,float} 
\usepackage{indentfirst}
\usepackage{lmodern}
\usepackage[T1]{fontenc} 
\usepackage{enumerate,listings,verbatim,paralist}
\usepackage[colorlinks=true,citecolor=blue]{hyperref}
\usepackage{extarrows}
\usepackage{pdfpages}
\usepackage[normalem]{ulem}
\usepackage{appendix}

\usepackage{setspace,xspace}
\AtBeginDocument{%
\addtolength\abovedisplayskip{-0.15\baselineskip}%
\addtolength\belowdisplayskip{-0.15\baselineskip}%
\addtolength\abovedisplayshortskip{-0.15\baselineskip}%
\addtolength\belowdisplayshortskip{-0.15\baselineskip}%
}

\newtheorem{thm}{Theorem} [section]
\newtheorem{prop}[thm]{Proposition}
\newtheorem{coro}[thm]{Corollary}
\newtheorem{lemma}[thm]{Lemma}
\newtheorem{defn}{Definition}[section]
\newtheorem{assmp}{Assumption}
\newtheorem{remark}{Remark}[section]

\numberwithin{equation}{section} 

\renewcommand{\geq}{\geqslant}
\renewcommand{\leq}{\leqslant}
\renewcommand{\ge}{\geqslant}
\renewcommand{\le}{\leqslant}

\newcommand{\citeprop}[1]{Proposition \ref{#1}}
\newcommand{\citecoro}[1]{Corollary \ref{#1}}
\newcommand{\citelem}[1]{Lemma \ref{#1}}
\newcommand{\citedefn}[1]{Definition \ref{#1}}
\newcommand{\citeassmp}[1]{Assumption \ref{#1}}

\newcommand{\citesec}[1]{Section \ref{#1}}

\newcommand{\opfont}{\mathbb}

\newcommand{\BE}[2][]{\ensuremath{\operatorname{\opfont{E}}^{#1}\!\left[#2\right]}}
\newcommand{\bp}{\ensuremath{\opfont{P}}}
\newcommand{\BP}[2][]{\ensuremath{\operatorname{\opfont{P}}^{#1}\!\left(#2\right)}}
\newcommand{\BF}{\ensuremath{\mathcal{F}}}

\newcommand{\R}{\ensuremath{\operatorname{\mathbb{R}}}}
\newcommand{\var}[1]{\ensuremath{\operatorname{{V}ar}\!\left(#1\right)}}

\newcommand{\dd}{\ensuremath{\operatorname{d}\! }}

\newcommand{\ds}{\ensuremath{\operatorname{d}\! s}}

\newcommand{\ddp}{\ensuremath{\operatorname{d}\! p}}

\newcommand{\setq}{\mathscr{Q}} 

\newcommand{\setc}{\mathscr{C}}

\newcommand{\idd}[1]{\ensuremath{\operatorname{\mathds{1}}_{#1}}}

\newcommand{\nn}{\nonumber}

\newcommand{\BV}{\ensuremath{\mathscr{E}}}
\newcommand{\einf}{\ensuremath{\mathrm{ess\:inf\:}}}
\newcommand{\esup}{\ensuremath{\mathrm{ess\:sup\:}}}

\newcommand{\barq}{\overline{Q}}

\newcommand{\ep}{\varepsilon}
\newcommand{\op}{\mathcal{L}} 
\newcommand{\oph}{\mathcal{H}}

\newcommand{\lam}{\lambda}

\newcommand{\pw}{\varpi}

\newcommand{\mbar}{\overline m} 
\newcommand{\barxi}{\overline{\xi}} 
\newcommand{\setrho}{\mathcal{U}_{\rho}}

\begin{document}
\title{Rank-dependent utility maximization\\ under a variance constraint}
\date{}
\author{
Xinyu Chen\thanks{Department of Applied Mathematics, The Hong Kong Polytechnic University, Kowloon, Hong Kong SAR, China. Email: \url{xyheartie@gmail.com}.}
\and
Zuo Quan Xu\thanks{Department of Applied Mathematics, The Hong Kong Polytechnic University, Kowloon, Hong Kong SAR, China. Email: \url{maxu@polyu.edu.hk}.}
}

\maketitle

\begin{abstract}
We study portfolio selection under rank-dependent utility
with a concave utility function, subject to  
no-bankruptcy constraint and an upper bound constraint on the variance
of terminal wealth. Although the objective is generally
nonconcave in terminal wealth, a quantile formulation
 yields a concave maximization problem over
 square-integrable, nonnegative, non-decreasing quantile
functions, with a linear budget constraint and a convex
variance constraint. 
 Under the stated assumptions, we establish constraint
activity below the reference variance threshold and prove
uniqueness of the constrained optimal quantile whenever it exists.
 We derive a variational characterization of the optimal
quantile and reformulate the first-order optimality conditions
using a tail function and complementarity with the quantile's
Stieltjes measure. These conditions provide a necessary
and sufficient integral--complementarity characterization of
optimality and identify intervals on which the optimal quantile
is constant, yielding a free-boundary interpretation. When the
cumulative weighting function is absolutely continuous, the
characterization admits an integro-differential representation. 
We also develop a direct discretization of the quantile
problem and use numerical examples to illustrate the effects
of the variance bound on the optimal terminal wealth distribution.
In particular, the numerical examples illustrate how a tighter
variance bound can raise terminal wealth in high-pricing-kernel
states at the cost of lower wealth in low-pricing-kernel states.
The performance becomes more stable with a tighter variance bound.

\end{abstract}

\section{Introduction}

Portfolio selection is a central problem in financial economics and
operations research. Two classical approaches have shaped its
development. Markowitz \cite{M52} introduced the mean--variance
framework, in which an investor trades off expected return against
variance. Merton \cite{M71} developed a continuous-time framework for
optimal consumption and investment under expected utility. These
approaches emphasize different aspects of investment decisions:
expected utility specifies preferences over uncertain outcomes,
whereas variance measures the dispersion of those outcomes. Combining
a preference criterion with an explicit variance constraint therefore
provides a natural framework for studying investment decisions under
risk limits.

Despite its analytical tractability, expected utility theory does not
fully account for observed choices under risk. Allais \cite{A53} and
Kahneman and Tversky \cite{KT79} documented decision patterns that
challenge its descriptive validity. Such observations motivated
alternative preference models incorporating probability weighting.
Rank-dependent utility (RDU) combines a utility function that evaluates
outcomes with a probability-weighting function that assigns decision
weights according to their ranks in the outcome distribution. Yaari
\cite{Y87} developed the dual theory of choice under risk, corresponding
to linear utility with probability distortion. Prelec \cite{P98}
studied the structure of probability-weighting functions, and
Abdellaoui \cite{A00} investigated the empirical elicitation of utility
and probability weighting. These developments provide a basis for
incorporating rank-dependent preferences into portfolio selection.

Probability weighting introduces substantial mathematical challenges.
Although the RDU objective is law-invariant, it is generally
nonconcave in terminal wealth, even when the utility function is
concave. Standard expected utility methods therefore do not apply
directly. Jin and Zhou \cite{JZ08} studied continuous-time behavioral
portfolio selection under cumulative prospect theory using a
martingale approach. He and Zhou \cite{HZ11} developed a general
quantile formulation in which the decision variable is the quantile
function of terminal wealth. Their framework accommodates a broad
class of law-invariant objectives and distributional constraints.
Carlier and Dana \cite{CD11} provided related theoretical foundations
for optimization with law-invariant preferences. Quantile methods have
also been applied to insurance design under rank-dependent preferences;
see Bernard, He, Yan, and Zhou \cite{BHYZ15}, Jin, Xu, and Zou
\cite{JXZ24}, Xu, Zhou, and Zhuang \cite{XZZ19}, and Xu
\cite{X23,X25}.

A particularly relevant development is the quantile optimization
method of Xu \cite{X16}. Through a change of variables and a relaxation
argument, that method avoids restrictive monotonicity conditions used
in some earlier approaches. For the RDU portfolio problem considered
there, it connects quantile optimization to expected utility
maximization under a modified pricing kernel and provides conditions
for feasibility, well-posedness, attainability, and uniqueness.
The quantile perspective is also useful when terminal wealth is
subject to additional distributional constraints, because many such
constraints have explicit expressions in terms of its quantile
function.

A preference criterion alone does not ensure compliance with an
externally specified risk limit. Investors and financial institutions
may therefore seek to maximize their investment objectives while
restricting particular features of the terminal wealth distribution.
A substantial literature examines portfolio selection under such
constraints. He, Jin, and Zhou \cite{HJZ15} studied dynamic portfolio
choice with weighted Value-at-Risk (VaR), and Wei \cite{W18} investigated
expected utility maximization under weighted-VaR risk management.
Mi and Xu \cite{MX23} considered RDU portfolio selection under a VaR
constraint and under joint VaR and portfolio-insurance constraints.
These studies distinguish the investor's preference criterion from
the risk restrictions imposed on the investment decision.

In this paper, we impose a direct upper bound on the variance of
terminal wealth. Variance measures dispersion around the mean across
the entire distribution and, unlike VaR, is not associated with a
single quantile level. It treats upward and downward deviations
symmetrically and should therefore be interpreted as a dispersion
constraint rather than a dedicated measure of downside risk.
Nevertheless, its transparency and classical role in portfolio
selection make it a useful risk-control tool alongside an RDU
objective. In our model, utility and probability weighting describe
how the investor evaluates uncertain wealth, while the variance bound
specifies the permitted dispersion of the resulting distribution.

Variance-related restrictions have also been studied in distributional
optimization and insurance. Hou and Xu \cite{HX16} used quantile
techniques to solve a robust Markowitz mean--variance problem involving
an intractable claim. Boudt, Dragun, and Vanduffel \cite{BDV22} studied
optimal payoffs for Yaari investors under variance constraints.
In insurance, Xu \cite{X23} combined RDU preferences with the
mean--variance premium principle. Chi, Zhou, and Zhuang \cite{CZZ24}
studied insurance design with variance restrictions on the insurer's
risk exposure, and Wang, Boonen, Jiang, and Zhang \cite{WBJZ26}
considered optimal insurance under distortion risk measures and a
variance constraint.

Our problem differs from these studies in both its formulation and
its analytical structure. Relative to the Yaari setting of Boudt,
Dragun, and Vanduffel \cite{BDV22}, we allow nonlinear concave utility.
Unlike Xu \cite{X23}, variance enters as a hard constraint on terminal
wealth rather than through an insurance premium principle. The
constraints in Chi, Zhou, and Zhuang \cite{CZZ24} and Wang, Boonen,
Jiang, and Zhang \cite{WBJZ26} arise in insurance-contract design,
whereas we study portfolio selection. Relative to Mi and Xu
\cite{MX23}, our constraint controls overall dispersion rather than
a specified quantile or a portfolio-insurance floor. Specifically,
we consider an RDU investor in a complete-market terminal wealth
framework, subject to a budget constraint, a no-bankruptcy constraint,
and an upper variance bound $\ell$.

The quantile formulation reveals a useful convex structure. For a
square-integrable quantile $Q$, the variance functional is
$$
\op(Q)
=
\int_0^1 Q(p)^2\,\ddp
-
\left(\int_0^1 Q(p)\,\ddp\right)^2
=
\int_0^1
\left(
Q(p)-\int_0^1 Q(t)\,\dd t
\right)^2\,\ddp.
$$
This functional is convex because it is the squared $L^2$-norm of
the linear centering map. It is not strictly convex, since adding
a constant to $Q$ leaves its variance unchanged. In quantile space,
the budget constraint is linear and the RDU objective is concave
when the utility function is concave. Consequently, the portfolio
problem becomes a concave maximization problem over a convex feasible
set, despite the generally nonconcave objective in the original
terminal wealth formulation.

We exploit this structure to study constraint activity and characterize
optimality. Under the stated finiteness and attainment assumptions,
we establish strict monotonicity of the value function in the budget
and, below a minimum-variance reference threshold, in the variance
tolerance. These properties yield binding constraints and positive
Lagrange multipliers. The positive variance multiplier also allows
us to prove uniqueness of the constrained optimal quantile whenever
it exists, without requiring strict concavity of the utility function.
The argument uses the fact that equality in the convexity inequality
for variance is possible only when two quantiles differ by a constant;
the binding budget constraint then eliminates that difference.

To characterize the optimizer, we first derive a variational inequality
and establish the marginal integrability needed for its interpretation.
We collect its marginal terms into a signed measure and introduce
the associated tail function $\oph$. The resulting complementarity
conditions link $\oph$ to the Stieltjes measure $\dd\barq$ of the
optimal quantile. When the weighting measure is atomless, $\oph$ is
continuous and nonnegative, and $\dd\barq$ is supported on the contact
set $\{\oph=0\}$. Thus the optimal quantile is constant on every open
interval where $\oph$ is strictly positive. This gives the problem
a free-boundary interpretation, with contact and non-contact regions
determined jointly with the optimizer. Together with the budget and
variance conditions, these relations provide an
integral--complementarity characterization of optimality. If the
cumulative weighting function is additionally absolutely continuous,
the tail relation admits an ordinary integro-differential equation
(OIDE) representation.

The main contributions of this paper are threefold.

First, we formulate an RDU portfolio selection problem with nonlinear
concave utility, nonnegative terminal wealth, and a direct upper bound
on terminal wealth variance. The formulation separates the investor's
preferences from an explicit dispersion limit and complements
existing work on Yaari preferences, variance-constrained insurance,
and RDU portfolio selection under VaR-type constraints.

Second, we develop a variational and complementarity analysis of the
quantile problem. Under the stated assumptions, we establish constraint
activity, positive multipliers, and uniqueness conditional on
existence. We then obtain necessary and sufficient optimality
conditions in terms of the candidate quantile and its tail function.
The characterization accommodates atomless weighting measures,
including singular measures, and admits an integro-differential
representation under additional absolute continuity.

Third, we develop a direct discretization of the primal quantile
problem, imposing nonnegativity and monotonicity in the
finite-dimensional formulation. We reconstruct a discrete tail
function from the optimality conditions and use numerical examples
to investigate the optimal wealth distribution and its response to
changes in the variance tolerance.

The remainder of the paper is organized as follows.
\citesec{problem} formulates the portfolio problem and introduces
the reference problem without a variance constraint.
\citesec{sec:optimal} develops the quantile formulation, studies
constraint activity and uniqueness, and establishes the variational
and integral--complementarity characterizations.
\citesec{sec:numberical} presents the numerical method and examples.

\subsection*{Notation}

Throughout the paper, we work on an atomless probability space
$(\Omega,\BF,\bp)$. For a real-valued random variable $Y$, let
$F_Y(x):=\BP{Y\leq x}$ denote its cumulative distribution function,
and define its right-continuous quantile function by
$$
Q_Y(p)
:=
\inf\bigl\{z\in\R\bigm|F_Y(z)>p\bigr\},
\qquad p\in(0,1).
$$
Since $Q_Y$ is non-decreasing, its endpoint limits exist in the
extended real line. We adopt the conventions
$$
Q_Y(0):=\lim_{p\downarrow0}Q_Y(p),
\qquad
Q_Y(1):=\lim_{p\uparrow1}Q_Y(p).
$$
Then $Q_Y(0)=\einf Y$ and $Q_Y(1)=\esup Y$. In particular,
$Y$ is essentially bounded if and only if
$$
-\infty<Q_Y(0)\leq Q_Y(1)<\infty.
$$

Let $\setq$ denote the class of quantile functions:
$$
\setq
:=
\Bigl\{
Q:(0,1)\to\R
\Bigm|
\text{$Q$ is non-decreasing and right-continuous}
\Bigr\}.
$$
For each $Q\in\setq$, we use the endpoint conventions
$$
Q(0):=\lim_{p\downarrow0}Q(p),
\qquad
Q(1):=\lim_{p\uparrow1}Q(p),
$$
allowing extended real values.

The no-bankruptcy constraint leads to the class of nonnegative
terminal wealth
$$
L_+^0
:=
\bigl\{
\xi:\Omega\to[0,\infty)
\;\big|\;
\text{$\xi$ is $\BF$-measurable}
\bigr\},
$$
where random variables are identified up to $\bp$-almost sure
equality. Its associated class of quantile functions is
$$
\setq_+
:=
\Bigl\{
Q\in\setq
\Bigm|
Q(0)\geq0
\Bigr\}.
$$

For the variance-constrained problem, we work with
$$
L_+^2
:=
\left\{
\xi\in L_+^0
\;\middle|\;
\BE{\xi^2}<\infty
\right\},
$$
and the associated quantile class
$$
\setq_+^2
:=
\Bigl\{
Q\in\setq_+
\Bigm|
\int_0^1Q(p)^2\,\ddp<\infty
\Bigr\}.
$$
For $\xi\in L_+^0$, square integrability is equivalent to
$Q_\xi\in\setq_+^2$. Since the probability space is atomless,
every $Q\in\setq_+^2$ is the quantile function of some
$\xi\in L_+^2$; for example, one may take $\xi=Q(U)$ with
$U\sim\mathrm{Unif}(0,1)$.

For $x\in\R$, write $x_+:=\max\{x,0\}$ and
$x_-:=\max\{-x,0\}$. The abbreviations a.s., a.e., and w.r.t.
stand for almost surely, almost everywhere, and with respect to,
respectively. Unless another measure is specified, a.s. refers
to $\bp$ and a.e. refers to Lebesgue measure. Quantile functions
are evaluated using their right-continuous representatives.
Statements involving the weighting measure or Stieltjes measures
specify the relevant measure explicitly.

\section{Problem formulation}\label{problem}

\subsection{Risk measure}

Let $u:[0,\infty)\to\R$ be a continuous, strictly increasing,
and concave utility function. Assume that $u$ is continuously
differentiable on $(0,\infty)$ and normalized by $u(0)=0$.
Let $w$ be a Borel probability measure on $[0,1]$ satisfying
$$
w(\{0\})=w(\{1\})=0.
$$
This endpoint condition avoids assigning decision weight to
possibly infinite endpoint quantiles. Define the associated
cumulative weighting function by
$$
\pw(p):=w([0,p]),\qquad p\in[0,1].
$$
Thus $\pw$ is non-decreasing and right-continuous, with $\pw(0)=0$
and $\pw(1)=1$.

For a nonnegative random variable $Y$, its rank-dependent
utility is defined by
\begin{equation}\label{vdef}
\BV(u(Y))
:=
\int_{[0,1]}u(Q_Y(p))\,\dd\pw(p).
\end{equation}
Because $u(Y)\geq0$, this integral is well defined as an
extended real number in $[0,\infty]$, although it need not be
finite under the assumptions stated so far. The functional
$\BV$ is a law-invariant, Choquet-type expectation and is
generally nonlinear. When $w$ is Lebesgue measure, or
equivalently $\pw(p)=p$, it reduces to ordinary expectation:
$$
\BV(u(Y))
=
\int_0^1u(Q_Y(p))\,\dd p
=
\BE{u(Y)}.
$$

\subsection{The reference problem}
We work in the static terminal wealth formulation of a complete,
arbitrage-free financial market. We assume the existence of a pricing
kernel (also called a stochastic discount factor) $\rho$ such that every
nonnegative contingent claim $\xi\in L_+^0$ with $\BE{\rho\xi}<\infty$
is attainable at replication cost $\BE{\rho\xi}$. By absence of
arbitrage, $\rho>0$ almost surely. We further assume that $\rho$ is square integrable and 
non-degenerate, i.e., not constant almost surely.
We denote by $\setrho$ the class of uniform random variables on
$\Omega$ that is comonotone with $\rho$: 
$$
\setrho
:=
\Bigl\{
U:\Omega\to(0,1)
\Bigm|
\text{$U$ is $\BF$-measurable, }
U\sim\mathrm{Unif}(0,1),\ 
\rho=Q_\rho(U)\ \bp\text{-a.s.}
\Bigr\}.
$$
Since the underlying probability space is atomless, $\setrho$ is
nonempty (see, e.g., \cite{X14}). In particular, when $\rho$ is atomless, we have 
$\setrho=\{F_{\rho}(\rho)\}$ is singleton.

Given an initial budget $x>0$, consider the RDU maximization problem
\begin{align}\label{p0}
\sup_{\xi\in L_+^0}
&\quad \BV(u(\xi))
\\
\mathrm{s.t.}
&\quad \BE{\rho\xi}\leq x.
\nn
\end{align}
Its optimal value, as a function of $x$, is denoted by $V_{\infty}(x)$.
The inequality $\BE{\rho\xi}\leq x$ is called the budget constraint in
the financial economics literature. This problem and its quantile
formulation have been studied and solved independently by Xia and Zhou
\cite{XZ16} and Xu \cite{X16} using different methods under appropriate assumptions.

The associated quantile problem of \eqref{p0} is given by
\begin{align}\label{q0}
\sup_{Q\in\setq_+}
&\quad \int_{[0,1]}u(Q(p))\,\dd\pw(p)
\\
\mathrm{s.t.}
&\quad \int_0^1Q_\rho(1-p)Q(p)\,\dd p\leq x.
\nn
\end{align}
We refer to \eqref{p0} (as well as \eqref{q0}) as the reference problem, which
imposes no variance constraint.

To explain the equivalence between \eqref{p0} and \eqref{q0}, the
rearrangement inequality gives
$$
\BE{\rho\xi}
\geq
\int_0^1Q_\rho(1-p)Q_\xi(p)\,\dd p
$$
for every $\xi\in L_+^0$. Thus the quantile of any feasible terminal
wealth in \eqref{p0} is a feasible solution for \eqref{q0}, and its
objective value is the same as in \eqref{p0}. This means that the
optimal value of \eqref{q0} is no less than the optimal value of
\eqref{p0}.

Conversely, for any feasible solution $Q$ for \eqref{q0} and any
$U\in\setrho$, define
$$
\xi:=Q(1-U).
$$
Then $\xi$ has quantile function $Q$ and anti-comonotone with $\rho$, and
$$
\BE{\rho\xi}
=
\int_0^1Q_\rho(1-p)Q(p)\,\dd p\leq x.
$$
This implies that $\xi$ is feasible for \eqref{p0}, and its
objective value is the same as in \eqref{q0}. Hence the optimal
value of \eqref{p0} is no less than the optimal value of \eqref{q0}.

Therefore, \eqref{p0} and \eqref{q0} have the same optimal value
$V_{\infty}(x)$.

\begin{remark}
The above analysis shows that if $\xi_x$ is an optimal solution to \eqref{p0} then its quantile function is an optimal solution to \eqref{q0}. Meanwhile, 
if $\barq_x$ is an optimal quantile for \eqref{q0}, then
\begin{align}\label{xi_x}
\xi_x:=\barq_x(1-U),~~U\in\setrho,
\end{align}
is an optimal terminal wealth for \eqref{p0}. Note the choice of $U\in\setrho$ does not affect the distribution of $\xi_x$. 

The existence, explicit characterization, and uniqueness of
$\barq_x$ require additional assumptions on the utility function,
the probability weighting measure, and the pricing kernel.
These properties do not follow from the preceding assumptions
alone. In particular, concavity of $u$ does not by itself imply
uniqueness of the optimal quantile.
\end{remark}

Because $V_{\infty}$ is non-decreasing, its set of finite values is an interval, possibly empty or equal to $(0,\infty)$. If $V_{\infty}$ is finite for at least one positive budget, one may define $x_{\infty}:=\sup\{x>0:V_{\infty}(x)<\infty\}$ and restrict the following analysis to $0<x<x_{\infty}$. The behavior at $x=x_{\infty}$ requires separate consideration. Arguments involving comparison with larger budgets must then be restricted to budgets within this interval.
For the easy of presentation, we impose the following finiteness assumption throughout the subsequent analysis.

\begin{assmp}\label{assmp0}
The reference value $V_{\infty}(x)$ is finite for every $x>0$.
\end{assmp}

\citeassmp{assmp0} holds whenever $u$ is bounded above. In particular, it holds for the normalized exponential utility $u(y)=1-e^{-\gamma y}$ with $\gamma>0$.

\begin{lemma}\label{increasingV}
Under \citeassmp{assmp0}, the reference value function $V_{\infty}$ is concave and non-decreasing on $(0,\infty)$.
\end{lemma}

\begin{proof}
Monotonicity follows from inclusion of the feasible sets.
To show the concavity, fix any $x_1,x_2>0$, $a\in(0,1)$, and $\ep>0$. Choose feasible quantiles $Q_i$ for \eqref{q0} at budget $x_i$ whose objective values exceed $V_{\infty}(x_i)-\ep$, for $i=1,2$. The quantile $aQ_1+(1-a)Q_2$ is feasible at budget $ax_1+(1-a)x_2$. Concavity of $u$ therefore gives
$$
V_{\infty}(ax_1+(1-a)x_2)\geq aV_{\infty}(x_1)+(1-a)V_{\infty}(x_2)-\ep.
$$
Letting $\ep\downarrow0$ proves concavity. 
\end{proof}

\subsection{The variance-constrained problem}

We now impose a direct upper bound on the variance of terminal
wealth. This constraint limits dispersion around mean terminal
wealth, independently of the investor's RDU preferences.
Although variance treats upward and downward deviations
symmetrically, it provides a transparent measure of the overall
dispersion of investment outcomes.

Given an initial budget $x>0$ and a variance tolerance
$\ell>0$, consider
\begin{align}\label{p1} 
\sup_{\xi\in L_+^2}
&\quad \BV(u(\xi))
\\
\mathrm{s.t.}
&\quad \BE{\rho\xi}\leq x,
~~~
\var{\xi}\leq\ell.
\nn
\end{align}
Its optimal value, as a function of $(x,\ell)$, is denoted by $V(x,\ell)$.
The constraint $\var{\xi}\leq\ell$ is called the variance constraint.
Because of it, we only focus on square-integrable terminal wealth $\xi\in L_+^2$. 
Since $\rho$ and $\xi$ are square-integrable, their product
is integrable, so the budget cost is finite. The constant
terminal wealth
$
\xi=\frac{x}{\BE{\rho}}
$
satisfies the budget constraint with equality and has
zero variance, hence it is feasible to \eqref{p1}.

For every finite $\ell>0$, 
$$
V(x,\ell)\leq V_{\infty}(x).
$$ 
On the other hand, for every feasible $\xi\in L_+^0$, the bounded
truncations $\xi_n:=\min\{\xi,n\}$ belong to $L_+^2$ and
remain budget-feasible. Their RDU values $\BV(u(\xi_n))$ increase to
$\BV(u(\xi))$ as $n\to\infty$ by the monotone convergence theorem.
Therefore, we have $$
\lim_{\ell\to\infty}V(x,\ell)=V_{\infty}(x).
$$

\subsection{The reference variance threshold}

To define a finite reference variance threshold, we make the
additional standing assumption that, for the budget $x>0$
under consideration, the reference value is finite and
\eqref{q0} admits an optimal quantile
$\barq_x\in\setq_+^2$. Let $\xi_x$ be the corresponding
optimal terminal wealth defined in \eqref{xi_x}, and set
\begin{align}\label{def:ellx}
\ell_x
:=
\var{\xi_x}, 
\end{align}
which is allowed to be infinity. 
If $\ell\geq\ell_x$, then $\xi_x$ is feasible for
\eqref{p1} and attains the reference value. Hence
$$
V(x,\ell)=V_{\infty}(x),
~~~ \ell\geq\ell_x.
$$
Conversely, $\xi_x$ itself is infeasible (and hence not optimal) for \eqref{p1}
when $\ell<\ell_x$.

Due to the presence of probability 
weighting in \eqref{q0}, its optimal solution may not be unique. 
Unless uniqueness of the reference optimal quantile is
established, $\ell_x$ may depend on the selected reference
optimizer. Thus $\ell<\ell_x$ alone does not exclude the
possibility that another reference optimizer satisfies the
variance constraint.
From now on, we assume $\barq_x$ is one of the reference optimizers 
that achieve the minimum variance. As a consequence, any reference optimizer $\xi$ to \eqref{p0}
satisfies $\var{\xi}\geq \ell_x$. 

In the subsequent analysis of the variance-constrained regime,
it suffices to focus on the case 
$$
0<\ell<\ell_x.
$$
Any additional conditions ensuring that the variance constraint
is active will be stated explicitly.

\subsection{Convex structure and analytical challenges}

The variance constraint is nonlinear, but it defines a convex
set. Indeed, for any square-integrable random variables
$\xi$ and $\eta$ and any constant $\theta\in[0,1]$, one has 
$$
\var{\theta\xi+(1-\theta)\eta}
\leq
\theta\var{\xi}+(1-\theta)\var{\eta}.
$$
This follows because variance is the squared $L^2$-norm
of the linear centering map
$\xi\mapsto\xi-\BE{\xi}$.
Consequently, the feasible set of \eqref{p1} is convex.

The principal difficulty in the terminal wealth formulation \eqref{p1}
is that the RDU objective is generally not concave in the
random variable $\xi$, even when $u$ is concave.
Moreover, probability distortion prevents a direct application
of the standard expected utility dynamic programming and
stochastic maximum principle methods without additional
reformulation.

The quantile formulation resolves the first of these difficulties.
The class $\setq_+^2$ is convex, the budget functional is
linear, and the variance operator $\op$ defined in \eqref{opq} is convex on $L^2(0,1)$.
In addition, concavity of $u$ implies concavity of
$$
Q\mapsto\int_{[0,1]}u(Q(p))\dd\pw(p)
$$
on its domain of finiteness.
Thus \eqref{q1} is a concave maximization problem over a
convex feasible set. In the following section, we exploit
this structure to develop Lagrangian and variational
characterizations under the stated regularity conditions.

\section{Optimal solution to \eqref{p1} }\label{sec:optimal}

In this section, we analyze problem \eqref{p1} through its quantile formulation. We first establish some basic properties of the value functions and identify conditions under which the budget and variance constraints are active. We then derive a Lagrangian characterization and prove uniqueness of the constrained optimal quantile whenever it exists.

\subsection{Quantile formulation}

For a square-integrable quantile function $Q\in L^2(0,1)$, define
\begin{align}\label{opq}
\op(Q)&:=\int_0^1Q(p)^2\ddp-\left(\int_0^1Q(p)\ddp\right)^2=\int_0^1\left(Q(p)-\int_0^1Q(t)\dd t\right)^2\ddp.
\end{align}
The quantity $\op(Q)$ equals the variance of any random variable with quantile function $Q$. In particular, $\op$ is translation-invariant:
$$
\op(Q+c)=\op(Q),~~~ c\in\R.
$$

Since variance depends only on the distribution,
$\var{\xi}=\op(Q_\xi)$. The rearrangement argument used
for the reference problems therefore yields the equivalent
quantile formulation
\begin{align}\label{q1} 
\sup_{Q\in\setq_+^2}
&\quad \int_{[0,1]}u(Q(p))\dd\pw(p)
\\
\mathrm{s.t.}
&\quad \int_0^1Q_\rho(1-p)Q(p)\ddp\leq x,
~~~
\op(Q)\leq\ell.
\nn
\end{align}

By the rearrangement argument in \citesec{problem}, problems \eqref{p1} and \eqref{q1} have the same optimal value. If $\barq$ is an optimal quantile for \eqref{q1}, then
$$
\xi:=\barq(1-U),~~~ U\in\setrho,
$$
is an optimal terminal wealth for \eqref{p1}. Conversely, if $\xi$ is optimal for \eqref{p1}, then its quantile $Q_{\xi}$ is feasible for \eqref{q1} and has the same objective value, and hence is optimal for \eqref{q1}. It therefore suffices to solve the quantile problem \eqref{q1}.

\subsection{Convexity and constraint activity}

We first establish the convexity of the variance functional.

\begin{lemma}[Convexity of $\op$]\label{lem:concave}
For any square-integrable quantile functions $Q_1,Q_2$ and any $a\in(0,1)$,
$$
\op(aQ_1+(1-a)Q_2)\leq a\op(Q_1)+(1-a)\op(Q_2).
$$
Equality holds if and only if $Q_1-Q_2$ is constant on $(0,1)$ for the chosen right-continuous representatives.
\end{lemma}

\begin{proof}
Write $c_i:=\int_0^1Q_i(p)\ddp$ for $i=1,2$. Direct calculation gives
\begin{align*}
&a\op(Q_1)+(1-a)\op(Q_2)-\op(aQ_1+(1-a)Q_2)\\
&~~~=a(1-a)\int_0^1\big(Q_1(p)-Q_2(p)-(c_1-c_2)\big)^2\ddp\geq0.
\end{align*}
Equality holds precisely when $Q_1-Q_2=c_1-c_2$ a.e. Since $Q_1-Q_2$ is right-continuous on $(0,1)$, this equality then holds at every point of $(0,1)$. Conversely, a constant difference makes the displayed integral zero.
\end{proof}

\begin{lemma}[Joint concavity of the value function]\label{lem:joint-concavity:joint-concavity}
Under \citeassmp{assmp0}, the function $V$ is finite, jointly concave, and non-decreasing in each argument on $(0,\infty)^2$.
\end{lemma}

\begin{proof}
Finiteness follows from $0\leq V(x,\ell)\leq V_{\infty}(x)<\infty$, and monotonicity follows from inclusion of the feasible sets. To prove concavity, fix $(x_i,\ell_i)\in(0,\infty)^2$ for $i=1,2$, $a\in(0,1)$, and $\ep>0$. Choose feasible quantiles $Q_i$ whose objective values exceed $V(x_i,\ell_i)-\ep$. By linearity of the budget functional and \citelem{lem:concave}, the quantile $aQ_1+(1-a)Q_2$ is feasible at $(ax_1+(1-a)x_2,a\ell_1+(1-a)\ell_2)$. Concavity of $u$ gives
$$
V(ax_1+(1-a)x_2,a\ell_1+(1-a)\ell_2)\geq aV(x_1,\ell_1)+(1-a)V(x_2,\ell_2)-\ep.
$$
Letting $\ep\downarrow0$ proves the claim.
\end{proof}

We now establish strict monotonicity in the initial budget $x$. 
\begin{lemma}[Strict monotonicity in $x$]\label{lemma_l}
Under \citeassmp{assmp0}, for every fixed $\ell>0$, the map $x\mapsto V(x,\ell)$ is strictly increasing on $(0,\infty)$.
\end{lemma}

\begin{proof}
Fix any $0<x_1<x_2$ and $\ell>0$. Because $w$ is a probability measure with $w(\{1\})=0$, there exists $a\in(0,1)$ such that $w([0,a])>0$. For every quantile $Q\in\setq_+^2$ feasible at $(x_1,\ell)$, monotonicity and the budget constraint give
$$
Q(a)\int_a^1Q_\rho(1-p)\ddp\leq\int_a^1Q_\rho(1-p)Q(p)\ddp\leq x_1.
$$
Since $\rho>0$ almost surely, the integral multiplying $Q(a)$ is strictly positive. Hence
\begin{align}\label{estimate1}
Q(p)\leq Q(a)\leq b:=\frac{x_1}{\int_a^1Q_\rho(1-p)\ddp},~~~ p\in[0,a].
\end{align}

Choose a constant $c$ such that
$$
0<c<\frac{x_2-x_1}{\BE{\rho}},
$$
and define
$$
\ep:=\big(u(b+c)-u(b)\big) w([0,a]).
$$
Since $u$ is strictly increasing and $ w([0,a])>0$, we have $\ep>0$. 
By finiteness of $V(x_1,\ell)$, there exists a feasible quantile $Q_\ep$ at $(x_1,\ell)$ satisfying
$$
\int_{[0,1]}u(Q_\ep(p))\dd\pw(p)>V(x_1,\ell)-\ep.
$$
Set $\widetilde Q_\ep:=Q_\ep+c$. Translation invariance gives
$$
\op(\widetilde Q_\ep)=\op(Q_\ep)\leq\ell,
$$
while
\begin{align*}
\int_0^1Q_\rho(1-p)\widetilde Q_\ep(p)\ddp&=\int_0^1Q_\rho(1-p)Q_\ep(p)\ddp+c\BE{\rho}\\
&\leq x_1+c\BE{\rho}<x_2.
\end{align*}
Thus $\widetilde Q_\ep$ is feasible at $(x_2,\ell)$.

Concavity of $u$ implies that $y\mapsto u(y+c)-u(y)$ is non-increasing on $[0,\infty)$. By \eqref{estimate1},
$$
u(Q_\ep(p)+c)-u(Q_\ep(p))\geq u(b+c)-u(b),~~~ p\in[0,a].
$$
On the remaining interval the utility increment is nonnegative. Consequently,
\begin{align*}
V(x_2,\ell)&\geq\int_{[0,1]}u(\widetilde Q_\ep(p))\dd\pw(p)\\
&\geq\int_{[0,1]}u(Q_\ep(p))\dd\pw(p)+\big(u(b+c)-u(b)\big) w([0,a])\\
&=\int_{[0,1]}u(Q_\ep(p))\dd\pw(p)+\ep\\
&>V(x_1,\ell).
\end{align*}
This proves the strict monotonicity in $x$.
\end{proof}

To obtain strict monotonicity w.r.t. the variance tolerance $\ell$, we require a minimum-variance reference optimizer and attainment along a sequence approaching its variance.

\begin{assmp}\label{assmp1}
For the fixed budget $x>0$, the reference problem \eqref{q0} admits a square-integrable optimal quantile $\barq_x$ whose variance is minimal among all its square-integrable optimal quantiles. There exists a sequence $0<\ell_n\uparrow\ell_x$ such that \eqref{q1} admits an optimal solution at each $(x,\ell_n)$.
\end{assmp}

The definition of $\ell_x$ agrees with \eqref{def:ellx}, with the reference optimizer selected to have minimum variance. If the reference optimal quantile is unique and square-integrable, the minimum-variance requirement is automatic. Unlike \citeassmp{assmp0}, \citeassmp{assmp1} includes attainment requirements and does not follow merely from boundedness of $u$.

\begin{lemma}[Strict monotonicity in $\ell$]\label{lem:strict-ell}
Under \citeassmp{assmp0} and \citeassmp{assmp1}, the map $\ell\mapsto V(x,\ell)$ is strictly increasing on $(0,\ell_x)$.
\end{lemma}

\begin{proof}
For each $n\geq 1$, let $Q_n$ be an optimal quantile at $(x,\ell_n)$. Since $\barq_x$ is feasible at $(x,\ell_x)$,
$$
V(x,\ell_x)=V_{\infty}(x).
$$
If $V(x,\ell_n)=V_{\infty}(x)$ for some $n$, then $Q_n$ would be a square-integrable reference optimizer with $\op(Q_n)\leq\ell_n<\ell_x$, contradicting the minimum-variance property of $\barq_x$. Thus
\begin{align}\label{ineq1}
V(x,\ell_n)<V(x,\ell_x),~~~ n\geq1.
\end{align}

Set $f(\ell):=V(x,\ell)$. The function $f$ is finite, concave, and non-decreasing on $(0,\infty)$, and therefore continuous there. Suppose that $f(\ell_i)=f(\ell_j)$ for some $0<\ell_i<\ell_j<\ell_x$. Monotonicity and concavity imply that, for every $t>\ell_j$,
$$
0\leq \frac{f(t)-f(\ell_j)}{t-\ell_j}\leq\frac{f(\ell_j)-f(\ell_i)}{\ell_j-\ell_i}=0.
$$
So $f$ is constant on $[\ell_j,\infty)$. This would give $f(\ell_n)=f(\ell_x)$ for all $n\geq j$,   contradicting to \eqref{ineq1}. Hence $f$ is strictly increasing on $(0,\ell_x)$.
\end{proof}

\begin{coro}[Active constraints]\label{coro:active-constraints}
Under \citeassmp{assmp0} and \citeassmp{assmp1}, fix $0<\ell<\ell_x$. If $\barq$ is an optimal quantile for \eqref{q1}, then
$$
\int_0^1Q_\rho(1-p)\barq(p)\ddp=x,~~~\op(\barq)=\ell.
$$
\end{coro}

\begin{proof}
If the budget constraint were slack, one could choose $x'>0$ strictly between the cost of $\barq$ and $x$. The quantile $\barq$ would then be feasible at $(x',\ell)$, implying $V(x',\ell)\geq V(x,\ell)$, contrary to \citelem{lemma_l}.

If the variance constraint were slack, one could choose $\ell'$ strictly between $\op(\barq)$ and $\ell$. Feasibility of $\barq$ at $(x,\ell')$ would imply $V(x,\ell')\geq V(x,\ell)$, contrary to \citelem{lem:strict-ell}.
\end{proof}

\subsection{Lagrangian characterization}

For $\lam$, $\mu>0$, define the Lagrangian functional
\begin{align}\label{def:J}
J_{\lam,\mu}(Q)&:=\int_{[0,1]}u(Q(p))\dd\pw(p)\nn\\
&~~~~-\lam\left(\int_0^1Q_\rho(1-p)Q(p)\ddp-x\right)-\mu\big(\op(Q)-\ell\big),~~~ Q\in\setq_+^2.
\end{align}
The associated penalized problem is
\begin{align}\label{q2}
\sup_{Q\in\setq_+^2}~ J_{\lam,\mu}(Q).
\end{align}

Every term in \eqref{def:J} is finite for $Q\in\setq_+^2$. Indeed, the budget cost is finite by the Cauchy--Schwarz inequality. Moreover, such a quantile is feasible for the reference problem at some finite positive budget, so \citeassmp{assmp0} implies finiteness of its RDU value.

\begin{prop}[Positive multipliers and strong duality]\label{prop:lagrange}
Under \citeassmp{assmp0} and \citeassmp{assmp1}, fix $0<\ell<\ell_x$. Then there exist multipliers $\lam>0$ and $\mu>0$ such that
$$
\sup_{Q\in\setq_+^2}J_{\lam,\mu}(Q)=V(x,\ell).
$$
If $\barq$ is an optimal quantile for \eqref{q1}, then it attains this supremum. Conversely, a maximizer of \eqref{q2} that satisfies the budget and variance constraints with equality is optimal for \eqref{q1}.
\end{prop}

\begin{proof}
By \citelem{lem:joint-concavity:joint-concavity}, $V$ is finite and concave on the open convex set $(0,\infty)^2$. Given any $(x,\ell)\in (0,\infty)\times(0,\ell_x)$, it therefore admits a supergradient $(\lam,\mu)$ at $(x,\ell)$, meaning that
$$
V(y,r)\leq V(x,\ell)+\lam(y-x)+\mu(r-\ell),~~ y>0,\ r>0.
$$
Together with \citelem{lemma_l}, it follows 
$$
0<V(y,\ell)-V(x,\ell)\leq\lam(y-x),~~y>x,
$$
so $\lam>0$. Similarly, choosing $\ell<r<\ell_x$ and $y=x$ and using \citelem{lem:strict-ell} give $\mu>0$.

For any $Q\in\setq_+^2$, write
$$
b:=\int_0^1Q_\rho(1-p)Q(p)\ddp,~~~ v:=\op(Q).
$$
The quantile $Q$ is feasible at $(b,v)$. Hence
\begin{align*}
\int_{[0,1]}u(Q(p))\dd\pw(p)&\leq V(b,v) \leq V(x,\ell)+\lam(b-x)+\mu(v-\ell).
\end{align*}
It follows $$
J_{\lam,\mu}(Q)\leq V(x,\ell).
$$

On the other hand, for every quantile feasible at $(x,\ell)$, non-negativity of the multipliers gives
$$
J_{\lam,\mu}(Q)\geq\int_{[0,1]}u(Q(p))\dd\pw(p).
$$
Taking the supremum over feasible quantiles proves
$$
\sup_{Q\in\setq_+^2}J_{\lam,\mu}(Q)=V(x,\ell).
$$
If $\barq$ is optimal for \eqref{q1}, \citecoro{coro:active-constraints} gives $J_{\lam,\mu}(\barq)=V(x,\ell)$, so $\barq$ also solves \eqref{q2}.

Conversely, if a maximizer $Q$ of \eqref{q2} satisfies both constraints with equality, then its RDU value equals $J_{\lam,\mu}(Q)=V(x,\ell)$, and it is optimal for \eqref{q1}.
\end{proof}

\begin{prop}[Uniqueness of the constrained optimal quantile]\label{prop:unique-quantile}
Under \citeassmp{assmp0} and \citeassmp{assmp1}, for every $0<\ell<\ell_x$, problem \eqref{q1} has at most one optimal quantile.
\end{prop}

\begin{proof}
Suppose that $Q_1$ and $Q_2$ are optimal for \eqref{q1}. By \citeprop{prop:lagrange}, both maximize $J_{\lam,\mu}$ for a multiplier pair with $\mu>0$. Concavity of the utility term, linearity of the budget term, and the identity in the proof of \citelem{lem:concave} imply
\begin{align}\label{strictconvex}
J_{\lam,\mu}\left(\frac{Q_1+Q_2}{2}\right)\geq\frac{J_{\lam,\mu}(Q_1)+J_{\lam,\mu}(Q_2)}{2}+\frac{\mu}{4}\int_0^1\big(Q_1(p)-Q_2(p)-(c_1-c_2)\big)^2\ddp,
\end{align}
where $c_i:=\int_0^1Q_i(p)\ddp$. Since both $Q_i$ attain the supremum of $J_{\lam,\mu}$, the integral must vanish. Thus $Q_1-Q_2$ is constant on $(0,1)$.

By \citecoro{coro:active-constraints}, both budget constraints bind. If $Q_1-Q_2=c$, then
$$
0=\int_0^1Q_\rho(1-p)\big(Q_1(p)-Q_2(p)\big)\ddp=c\BE{\rho}.
$$
Since $\BE{\rho}>0$, we obtain $c=0$. Hence $Q_1=Q_2$.
\end{proof}

\begin{remark}
Under the present assumptions, $J_{\lam,\mu}$ is concave but need not be strictly concave. Positive variance penalization gives strict concavity along directions that are not constant, but the variance term does not distinguish constant shifts. If $u$ is additionally strictly concave, then $J_{\lam,\mu}$ is strictly concave and the penalized problem \eqref{q2} has at most one maximizer. Without this additional assumption, uniqueness of the constrained optimal quantile still follows from \citeprop{prop:unique-quantile}.
\end{remark}

\subsection{Variational and complementarity characterization}

Fix the positive multipliers $\lam$ and $\mu$ obtained in \citeprop{prop:lagrange}. The concavity of $J_{\lam,\mu}$ permits a characterization of its maximizers through directional derivatives. Particular care is needed at zero, where the marginal utility may be infinite. We use the convention
$$
u'(0):=u'(0+):=\lim_{y\downarrow0}u'(y)\in(0,\infty],
$$
and interpret $0\cdot u'(0)$ as zero whenever $u'(0)=+\infty$.

\begin{prop}\label{prop:var}
Suppose \citeassmp{assmp0} holds. A quantile $\barq\in\setq_+^2$ solves \eqref{q2} if and only if
\begin{align}\label{variation}
&\int_{[0,1]}u'(\barq(p))(Q(p)-\barq(p))\dd\pw(p)-\lam\int_0^1Q_\rho(1-p)(Q(p)-\barq(p))\ddp\nonumber\\
&~~~-2\mu\int_0^1\left(\barq(p)-\int_0^1\barq(t)\dd t\right)(Q(p)-\barq(p))\ddp\leq0,~~~ Q\in\setq_+^2.
\end{align}
All   integrals in above are absolutely convergent.
Moreover, if $\barq\in\setq_+^2$ solves \eqref{q2}, then
\begin{align}\label{marginal-integrability}
\int_{[0,1]}u'(\barq(p))\dd\pw(p)<\infty,~~~\int_{[0,1]}Q(p)u'(\barq(p))\dd\pw(p)<\infty,~~~ Q\in\setq_+^2.
\end{align}
\end{prop}

\begin{proof}
Fix $Q\in\setq_+^2$ and define
$$
Q_\ep:=(1-\ep)\barq+\ep Q,~~~\ep\in[0,1].
$$
Since $\setq_+^2$ is convex, $Q_\ep\in\setq_+^2$. By \citeassmp{assmp0}, the utility integrals associated with $Q$, $\barq$, and $Q_\ep$ are finite.

For $0<\ep\leq 1$, set
$$
h_\ep(p):=\frac{u(Q_\ep(p))-u(\barq(p))}{\ep}=\frac{u((1-\ep)\barq(p)+\ep Q(p))-u(\barq(p))}{\ep}.
$$
Concavity of $u$ implies that $h_\ep(p)$ decreases as $\ep\downarrow0$ so that
$$
h_\ep(p)\geq h_1(p)=u(Q(p))-u(\barq(p)),~~~0<\ep\leq 1.
$$
The lower bound is integrable w.r.t. $\pw$. Moreover,
$$
h_\ep(p)\longrightarrow u'(\barq(p))(Q(p)-\barq(p)),~~~\text{as }~\ep\downarrow0,
$$
with the stated convention at zero. Applying monotone convergence after subtracting the integrable lower bound gives
$$
\lim_{\ep\downarrow0}\frac{\int_{[0,1]}u(Q_\ep(p))\dd\pw(p)-\int_{[0,1]}u(\barq(p))\dd\pw(p)}{\ep}=\int_{[0,1]}u'(\barq(p))(Q(p)-\barq(p))\dd\pw(p).
$$
The right integral is interpreted as an extended real integral, but its
negative part is integrable. Indeed, concavity and $u(0)=0$ imply
$$
yu'(y)\leq u(y),~~~ y>0,
$$
and hence, with the convention at zero,
$$
\big(u'(\barq(p))(Q(p)-\barq(p))\big)_-\leq\barq(p)u'(\barq(p))\leq u(\barq(p)).
$$
The claim follows as the upper bound is integrable w.r.t. $\pw$. 

The budget functional is linear, while direct differentiation of \eqref{opq} gives
$$
\left.\frac{\dd}{\dd\ep}\op(Q_\ep)\right|_{\ep=0}=2\int_0^1\left(\barq(p)-\int_0^1\barq(t)\dd t\right)(Q(p)-\barq(p))\ddp.
$$
Both the budget derivative and the variance derivative are finite by the Cauchy--Schwarz inequality.

If $\barq$ maximizes $J_{\lam,\mu}$, then
the right directional derivative of $J_{\lam,\mu}$ at $\barq$ in the direction $Q-\barq$ is nonpositive, namely 
\[\left.\frac{\dd}{\dd\ep}J_{\lam,\mu}(Q_\ep)\right|_{\ep=0}\leq0.\]
The preceding calculations therefore yield \eqref{variation}. 

We now show that all   integrals in \eqref{variation} are absolutely convergent. 
Indeed, the absolutely convergent of the integrals, except for the first one, follow from the Cauchy--Schwarz inequality. Because the negative part of the first integrand is integrable and the other terms are finite in \eqref{variation}, it follows from \eqref{variation} that 
$$
\int_{[0,1]}u'(\barq(p))\big((Q(p)-\barq(p))\big)_+\dd\pw(p)<\infty.
$$
This confirms that all   integrals in \eqref{variation} are absolutely convergent.

Taking $Q=\barq+1$ in the above inequality proves the first assertion in \eqref{marginal-integrability}. The second follows from the preceding absolute integrability and
$$
\int_{[0,1]}\barq(p)u'(\barq(p))\dd\pw(p)\leq\int_{[0,1]}u(\barq(p))\dd\pw(p)<\infty.
$$

Conversely, suppose \eqref{variation} holds. The same integrability argument shows that its utility term is finite. Concavity of $u$ and convexity of $\op$ give
$$
u(Q(p))-u(\barq(p))\leq u'(\barq(p))(Q(p)-\barq(p))
$$
and
$$
\op(Q)-\op(\barq)\geq2\int_0^1\left(\barq(p)-\int_0^1\barq(t)\dd t\right)(Q(p)-\barq(p))\ddp.
$$
Consequently,
\begin{align*}
J_{\lam,\mu}(Q)-J_{\lam,\mu}(\barq)&\leq\int_{[0,1]}u'(\barq(p))(Q(p)-\barq(p))\dd\pw(p)\\
&\quad-\lam\int_0^1Q_\rho(1-p)(Q(p)-\barq(p))\ddp\\
&\quad-2\mu\int_0^1\left(\barq(p)-\int_0^1\barq(t)\dd t\right)(Q(p)-\barq(p))\ddp\\
&\leq0.
\end{align*}
Thus $\barq$ solves \eqref{q2}.
\end{proof}


\begin{assmp}\label{zerocondition}
The pricing kernel and weighting measure satisfy
\begin{align}\label{zero-boundary-assumption}
\liminf_{p\downarrow0}\frac{\pw([0,p))+p}{\int_0^pQ_\rho(1-t)\dd t}=0.
\end{align}
\end{assmp}

\citeassmp{zerocondition} implies
$$
Q_\rho(1-p)\longrightarrow+\infty,~~~ p\downarrow0.
$$
This is equivalent to that $\rho$ is essentially unbounded from above. 
Indeed, if the upper endpoint of the pricing-kernel distribution were finite, the denominator in \eqref{zero-boundary-assumption} would be bounded above by a constant multiple of $p$, contradicting the assumption. Thus the pricing kernel must be essentially unbounded above. This property holds for the usual nondegenerate lognormal pricing kernel in the Black--Scholes model, although the full assumption also depends on $\pw$.

A sufficient condition for \citeassmp{zerocondition} is
$$
Q_\rho(1-p)\longrightarrow+\infty\quad\text{as }p\downarrow0,~~~\liminf_{p\downarrow0}\frac{\pw([0,p))}{p}<\infty.
$$
To see this, choose a sequence of $p$ approaching  0, along which $\pw([0,p))/p$ is bounded and use
$$
\frac{1}{p}\int_0^pQ_\rho(1-t)\dd t\geq Q_\rho(1-p)\longrightarrow+\infty.
$$

\begin{lemma}\label{lem:near-zero}
Suppose \citeassmp{assmp0} and \citeassmp{zerocondition} hold. If $\barq\in\setq_+^2$ solves \eqref{q2} with $\lam>0$ and $\mu>0$, then
$$
\barq(0)=0.
$$
\end{lemma}

\begin{proof}
Suppose instead that $q_0:=\barq(0)>0$. For $\ep\in(0,1/2)$, define
$$
Q^\ep(p):=\begin{cases}\frac12\barq(p),&0<p<\ep,\\\barq(p),&\ep\leq p<1.\end{cases}
$$
This function is nonnegative, non-decreasing, right-continuous, and square-integrable, so $Q^\ep\in\setq_+^2$. Set
$$
\mbar:=\int_0^1\barq(p)\ddp.
$$
Applying \citeprop{prop:var} with $Q=Q^\ep$ and multiplying the resulting inequality by $-2$ gives
\begin{align}\label{est1}
0&\leq\int_{[0,\ep)}u'(\barq(p))\barq(p)\dd\pw(p)-\lam\int_0^\ep Q_\rho(1-p)\barq(p)\ddp-2\mu\int_0^\ep(\barq(p)-\mbar)\barq(p)\ddp.
\end{align}

For $0\leq p\leq1/2$, the monotonicity of $\barq$ and concavity of $u$ imply
$$
q_0\leq\barq(p)\leq\barq(1/2)<\infty,~~~0\leq u'(\barq(p))\leq u'(q_0)<\infty.
$$
Therefore, the first and third integrals in \eqref{est1} are bounded in absolute value by $C\pw([0,\ep))$ and $C\ep$, respectively, for a constant $C>0$ independent of $\ep$. Moreover,
$$
\int_0^\ep Q_\rho(1-p)\barq(p)\ddp\geq q_0\int_0^\ep Q_\rho(1-p)\ddp.
$$
It follows that
$$
\lam q_0\leq C\frac{\pw([0,\ep))+\ep}{\int_0^\ep Q_\rho(1-p)\ddp}.
$$
Taking the lower limit as $\ep\downarrow0$ and using \citeassmp{zerocondition} gives $\lam q_0\leq0$, contradicting $\lam>0$ and $q_0>0$.
\end{proof}
 
\begin{assmp}\label{assmp2}
The weighting measure $\pw$ is atomless.
\end{assmp}

\begin{defn}\label{def:tail}
Let $\barq\in\setq_+^2$ satisfy
$$
\int_{[0,1]}u'(\barq(p))\dd\pw(p)<\infty,
$$
and set
$$
\mbar:=\int_0^1\barq(p)\ddp.
$$
Define the finite signed measure $\nu$ on $[0,1]$ by
$$
\dd\nu(p):=\big(\lam Q_\rho(1-p)+2\mu(\barq(p)-\mbar)\big)\ddp-u'(\barq(p))\dd\pw(p),
$$
where the Lebesgue-density term is understood on $(0,1)$ and assigns no mass to the endpoints. Its tail function is
$$
\oph(p):=\nu((p,1])=\int_p^1\big(\lam Q_\rho(1-s)+2\mu(\barq(s)-\mbar)\big)\ds-\int_{(p,1]}u'(\barq(s))\dd\pw(s),~~~ p\in[0,1].
$$
\end{defn}

The marginal-integrability requirement in \citedefn{def:tail} holds automatically for a maximizer of \eqref{q2}, by \citeprop{prop:var}. Under \citeassmp{assmp2}, the signed measure $\nu$ is atomless and its tail function $\oph$ is continuous on $[0,1]$. In particular, $\oph(1)=0$.

For any $R\in\setq_+^2$, let $\dd R$ denote its locally finite Stieltjes measure on $(0,1)$, characterized by
$$
\dd R((a,b]):=R(b)-R(a),~~~0<a<b<1.
$$
We take Stieltjes integrals over $(0,1)$ and introduce no atom at $1$, since $R(1)$ may be infinite.

\begin{lemma}\label{lem:boundary-term}
Suppose \citeassmp{assmp2} holds and $\nu$ is defined as in \citedefn{def:tail}. Let $R\in\setq_+^2$ satisfy
$$
\int_{[0,1]}R(p)u'(\barq(p))\dd\pw(p)<\infty.
$$
Then
$$
\int_{(0,1)}R(p)\dd|\nu|(p)<\infty,~~~\int_{(0,1)}|\oph(p)|\dd R(p)<\infty,
$$
and
\begin{align}\label{tail-identity}
\int_{(0,1)}R(p)\dd\nu(p)=\oph(0)R(0)+\int_{(0,1)}\oph(p)\dd R(p).
\end{align}
\end{lemma}

\begin{proof}
The Cauchy--Schwarz inequality gives
$$
\int_0^1R(p)\left|\lam Q_\rho(1-p)+2\mu(\barq(p)-\mbar)\right|\ddp<\infty.
$$
Together with the assumed utility-marginal integrability, this proves
$$
\int_{(0,1)}R(p)\dd|\nu|(p)<\infty.
$$

For $p\in(0,1)$, monotonicity and right continuity imply
$$
R(p)=R(0)+\int_{(0,p]}\dd R(t).
$$
Tonelli's theorem applied to the nonnegative measure $|\nu|$ gives
\begin{align*}
\int_{(0,1)}|\nu|([t,1))\dd R(t)&=\int_{(0,1)}\big(R(p)-R(0)\big)\dd|\nu|(p)\\
&\leq\int_{(0,1)}R(p)\dd|\nu|(p)<\infty.
\end{align*}
Since $|\oph(t)|\leq|\nu|([t,1))$, the asserted absolute integrability of the Stieltjes integral follows.

The same estimate justifies Fubini's theorem for $\nu$, yielding
\begin{align*}
\int_{(0,1)}R(p)\dd\nu(p)&=R(0)\nu((0,1))+\int_{(0,1)}\nu([t,1))\dd R(t)\\
&=\oph(0)R(0)+\int_{(0,1)}\oph(t)\dd R(t).
\end{align*}
The last equality uses atomlessness of $\nu$ and the absence of endpoint masses.
\end{proof}

\begin{remark}\label{rem:tail-applicable}
For an optimal quantile $\barq$, \eqref{marginal-integrability} ensures that \citelem{lem:boundary-term} applies to $\barq$ and every competitor $Q\in\setq_+^2$. 
\end{remark}
 
\begin{lemma}\label{lam:zero-point}
Suppose \citeassmp{assmp0} and \citeassmp{assmp2} hold. Let $\barq\in\setq_+^2$ satisfy the marginal-integrability requirement in \citedefn{def:tail}, and let $\oph$ be its associated tail function. Then the variational inequality \eqref{variation} is equivalent to
\begin{align}\label{opvar-general}
\oph(p)\geq0\quad(p\in[0,1]),~~~\oph(0)\barq(0)=0,~~~\int_{(0,1)}\oph(p)\dd\barq(p)=0.
\end{align}
In particular, if $\barq(0)=0$, these conditions reduce to
\begin{align}\label{opvar1}
\oph(p)\geq0\quad(p\in[0,1]),~~~\int_{(0,1)}\oph(p)\dd\barq(p)=0.
\end{align}
Under these conditions, $\dd\barq$ is supported on the contact set
$$
\setc:=\{p\in(0,1):\oph(p)=0\}.
$$
Thus $\barq$ is constant on every open interval on which $\oph$ is strictly positive. If $\barq$ is absolutely continuous on an interval $I\subset(0,1)$, then
$$
\oph(p)\barq'(p)=0,~~~\text{a.e. }p\in I.
$$
\end{lemma}

\begin{proof}
Suppose first that \eqref{variation} holds. By \citeprop{prop:var}, $\barq$ maximizes $J_{\lam,\mu}$ and satisfies \eqref{marginal-integrability}. Hence \citelem{lem:boundary-term} applies to every $Q\in\setq_+^2$. Define
$$
\Phi(Q):=\oph(0)Q(0)+\int_{(0,1)}\oph(p)\dd Q(p).
$$
The left-hand side of \eqref{variation} equals $-\int_{(0,1)}(Q-\barq)\dd\nu$, so \eqref{variation} is equivalent to
\begin{align}\label{opvar}
\Phi(Q)\geq\Phi(\barq),~~~ Q\in\setq_+^2.
\end{align}
Taking $Q\equiv0$ and $Q=2\barq$ gives $\Phi(\barq)=0$, and therefore $\Phi(Q)\geq0$ for every $Q\in\setq_+^2$. For any $a\in[0,1)$, taking $Q(p)=\idd{[a,1)}(p)$ gives $\oph(a)\geq0$. Together with $\oph(1)=0$, this proves non-negativity of $\oph$ on $[0,1]$.

Since both terms in
$$
0=\Phi(\barq)=\oph(0)\barq(0)+\int_{(0,1)}\oph(p)\dd\barq(p)
$$
are nonnegative, each must vanish. Thus \eqref{opvar-general} holds.

Conversely, suppose \eqref{opvar-general} holds. We first establish the marginal integrability needed to apply \citelem{lem:boundary-term} to arbitrary competitors. Fix $Q\in\setq_+^2$ and define $Q_n:=\min\{Q,n\}$. Since $Q_n$ is bounded and $\int u'(\barq)\dd\pw<\infty$, \citelem{lem:boundary-term} applies to $Q_n$. non-negativity of $\oph$ gives
$$
0\leq\oph(0)Q_n(0)+\int_{(0,1)}\oph(p)\dd Q_n(p)=\int_{(0,1)}Q_n(p)\dd\nu(p).
$$
Consequently,
\begin{align*}
\int_{[0,1]}Q_n(p)u'(\barq(p))\dd\pw(p)&\leq\int_0^1Q_n(p)\big(\lam Q_\rho(1-p)+2\mu(\barq(p)-\mbar)\big)\ddp\\
&\leq\int_0^1Q(p)\big|\lam Q_\rho(1-p)+2\mu(\barq(p)-\mbar)\big|\ddp.
\end{align*}
The right-hand side is absolutely integrable by the Cauchy--Schwarz inequality, while the left-hand side increases by monotone convergence. Hence
$$
\int_{[0,1]}Q(p)u'(\barq(p))\dd\pw(p)<\infty.
$$
Thus $\Phi(Q)$ is well defined for every $Q\in\setq_+^2$. The conditions in \eqref{opvar-general} imply $\Phi(\barq)=0$ and $\Phi(Q)\geq0$, proving \eqref{opvar} and hence \eqref{variation}.

Finally, continuity and non-negativity of $\oph$, together with the zero Stieltjes integral, imply that $\dd\barq$ is supported on $\setc$. On an interval where $\barq$ is absolutely continuous, $\dd\barq(p)=\barq'(p)\ddp$, giving the stated almost-everywhere complementarity relation.
\end{proof}

The conditions in \eqref{opvar-general} depend only on the candidate quantile and its tail function, rather than on all competing quantiles. They therefore provide a useful replacement for the infinite-dimensional variational inequality.

\subsection{Necessary and sufficient conditions}

\begin{thm}[Necessary conditions]\label{thm:oide-necessary}
Suppose \citeassmp{assmp0}, \citeassmp{assmp1}, \citeassmp{zerocondition}, and \citeassmp{assmp2} hold. If $\barq\in\setq_+^2$ solves \eqref{q1} with $0<\ell<\ell_x$, then 
$$
\int_{[0,1]}u'(\barq(p))\dd\pw(p)<\infty,
$$
and there exist $\lam,\mu>0$ such that $\barq$ satisfies the integral--complementarity system

\begin{equation}\label{oide_fomular}
\begin{cases}
\displaystyle\oph(p)=\int_p^1\big(\lam Q_\rho(1-s)+2\mu(\barq(s)-\mbar)\big)\ds-\int_{(p,1]}u'(\barq(s))\dd\pw(s),\\[2ex]
\oph(p)\geq0,\hfill p\in[0,1],\\[2ex]
\displaystyle\int_{(0,1)}\oph(p)\dd\barq(p)=0,~~~\barq(0)=0,\\[2ex]
\displaystyle\int_0^1Q_\rho(1-p)\barq(p)\ddp=x,\\[2ex]
\displaystyle\int_0^1\barq(p)^2\ddp=\mbar^2+\ell,\\[2ex]
\displaystyle \mbar:=\int_0^1\barq(p)\ddp.
\end{cases}
\end{equation}
\end{thm}

\begin{proof}
By \citeprop{prop:lagrange}, there exist positive multipliers such that $\barq$ maximizes $J_{\lam,\mu}$. \citeprop{prop:var} gives the variational inequality and marginal integrability. The tail representation follows from \citedefn{def:tail}, and \citelem{lem:near-zero} gives $\barq(0)=0$. The complementarity conditions follow from \citelem{lam:zero-point}. Finally, the binding budget and variance constraints follow from \citecoro{coro:active-constraints}.
\end{proof}

\begin{thm}[Sufficient conditions]\label{thm:oide-sufficient}
Suppose \citeassmp{assmp0} and \citeassmp{assmp2} hold. Let $\barq\in\setq_+^2$ satisfy
$$
\int_{[0,1]}u'(\barq(p))\dd\pw(p)<\infty.
$$
If the system \eqref{oide_fomular} holds for some $\lam$, $\mu>0$, then $\barq$ is the unique optimal quantile for \eqref{q1}. Moreover,
$$
\barxi:=\barq(1-U),~~~ U\in\setrho,
$$
is an optimal terminal wealth for \eqref{p1}.
\end{thm}

\begin{proof}
The system includes $\barq(0)=0$ and the complementarity conditions in \eqref{opvar1}. By \citelem{lam:zero-point}, these imply \eqref{variation}. \citeprop{prop:var} therefore shows that $\barq$ maximizes $J_{\lam,\mu}$ over $\setq_+^2$.

The last two equations in \eqref{oide_fomular} show that $\barq$ satisfies both constraints with equality. For any feasible $Q\in\setq_+^2$, positivity of the multipliers gives
$$
\int_{[0,1]}u(Q(p))\dd\pw(p)\leq J_{\lam,\mu}(Q)\leq J_{\lam,\mu}(\barq)=\int_{[0,1]}u(\barq(p))\dd\pw(p).
$$
Thus $\barq$ is optimal for \eqref{q1}.

To prove uniqueness, let $Q$ be another constrained optimizer. The preceding inequalities must all be equalities, so $Q$ also maximizes $J_{\lam,\mu}$ and both its constraints bind. Since $\mu>0$, the inequality \eqref{strictconvex} implies that $Q-\barq$ equals to a constant $c$. Equality of their budget costs then gives
$$
0=\int_0^1Q_\rho(1-p)(Q(p)-\barq(p))\ddp=c\BE{\rho}. 
$$ 
Since $\BE{\rho}>0$, the difference $c$ is zero, proving the uniqueness. 

Finally, for any $U\in\setrho$, the random variable $\barxi=\barq(1-U)$ has quantile function $\barq$ and satisfies
$$
\BE{\rho\barxi}=\int_0^1Q_\rho(1-p)\barq(p)\ddp=x,~~~\var{\barxi}=\op(\barq)=\ell.
$$
Its RDU value equals that of $\barq$, so it solves \eqref{p1}.
\end{proof}

\begin{remark}
Under \citeassmp{assmp2} alone, the weighting measure may be singular, so \eqref{oide_fomular} is an integral--complementarity system. If $\pw$ is additionally absolutely continuous with density $\pw'$, then $\oph$ is absolutely continuous and
$$
\oph'(p)=-\lam Q_\rho(1-p)-2\mu(\barq(p)-\mbar)+u'(\barq(p))\pw'(p),~~\text{a.e. }p\in(0,1),
$$
with terminal condition $\oph(1)=0$. Together with the mean relation, complementarity conditions, and budget and variance equalities, this gives an OIDE--complementarity representation.
\end{remark}

\section{Numerical Analysis}\label{sec:numberical}

We illustrate the optimality system \eqref{oide_fomular} by discretizing
the primal quantile problem. All   figures use the same model specification.

\subsection{Numerical specification}

We use the normalized exponential utility
\[
u(y)=1-e^{-y},\qquad u'(y)=e^{-y},\qquad y\ge0,
\]
and a lognormal pricing kernel
\[
\rho=\exp\Big(-\frac{\sigma^2}{2}+\sigma Z\Big),
\qquad Z\sim N(0,1),
\qquad \sigma=0.5,
\qquad x=1.
\]
Then $\BE{\rho}=1$, $\BE{\rho^2}=e^{\sigma^2}$. Let  $\Phi$
be the standard normal distribution function, then 
\[
Q_\rho(1-p)=\exp\Big(-\frac{\sigma^2}{2}-\sigma\Phi^{-1}(p)\Big),
\qquad 0<p<1.
\]
We use the Prelec weighting function \cite{P98}
\[
\pw(p)=g(p):=\exp\big(-(-\log p)^{\alpha}\big),
\qquad 0<p\le1,
\qquad g(0)=0,
\qquad \alpha=1.2.
\]

The partition consists of a uniform mesh of 2000 cells, augmented by
100 geometrically spaced nodes in $[10^{-11},10^{-2}]$ and 80 in
$[1-10^{-2},1-10^{-8}]$. After removing duplicate nodes, $N=2177$.

\subsection{Numerical approximation via primal discretization}

Let $0=p_0<p_1<\cdots<p_N=1$ be a partition of $[0,1]$. For
$i=1,\ldots,N$, define
\[
a_i:=p_i-p_{i-1},\qquad
w_i:=\pw(p_i)-\pw(p_{i-1}),\qquad
b_i:=\int_{p_{i-1}}^{p_i}Q_\rho(1-p)\ddp.
\]
We approximate a nonnegative quantile by the right-continuous step function
\[
Q_h(p):=q_i,\qquad p\in[p_{i-1},p_i),\quad i=1,\ldots,N,
\qquad Q_h(1):=q_N,
\]
with $0\le q_1\le\cdots\le q_N$. The cell weights $b_i$ are evaluated
exactly as $A(p_i)-A(p_{i-1})$, where
\[
 A(p)=\Phi\big(\Phi^{-1}(p)+\sigma\big),\quad A(0)=0,\quad A(1)=1.
\]
The corresponding discrete objective, mean, budget, and variance are
\begin{align*}
U_h(q)&:=\sum_{i=1}^N w_i u(q_i),&
 m_h(q)&:=\sum_{i=1}^N a_i q_i,\\
B_h(q)&:=\sum_{i=1}^N b_iq_i,&
 L_h(q)&:=\sum_{i=1}^N a_i(q_i-m_h(q))^2.
\end{align*}
These functionals are exact for the step quantile $Q_h$. We solve
\[
\max_{0\le q_1\le\cdots\le q_N} U_h(q)
\qquad\text{s.t.}\qquad B_h(q)\le x,\quad L_h(q)\le\ell.
\]

The discrete Lagrangian is
\[
 J^h_{\lam,\mu}(q)=U_h(q)-\lam(B_h(q)-x)-\mu(L_h(q)-\ell).
\]
Since $\partial L_h/\partial q_i=2a_i(q_i-m_h(q))$, we can fix a
provisional mean $m$ and solve the separable problem
\[
\min_{0\le q_1\le\cdots\le q_N}
\sum_{i=1}^N\big[-w_i u(q_i)+\lam b_iq_i+
\mu a_i(q_i-m)^2\big],
\]
for $\lam>0$ and $\mu\ge0$, imposing $m=m_h(q)$ afterwards. We use the
generalized pool-adjacent-violators algorithm. For a block $I$ of adjacent
indices, its level is zero if $\lam b_I-2\mu a_Im\ge w_Iu'(0)$;
otherwise, it solves $w_Iu'(z)=\lam b_I+2\mu a_I(z-m)$, where
$a_I,b_I,w_I$ denote the sums of the corresponding cell weights.
Adjacent blocks with decreasing levels are merged and their common level
is recomputed.

For the budget-only reference problem we set $\mu=0$ and determine $\lam$ from $B_h(q)=x$. For each constrained problem we solve
\[
B_h(q)=x,\qquad L_h(q)=\ell,\qquad m_h(q)=m
\]
for $(\lam,\mu,m)$ with positive multipliers. Denote the resulting
vector by $q^*$ and its step quantile by $\barq_h$.

Given $q^*$, write $m_h^*:=m_h(q^*)$ and let $H_i:=H_h(p_i)$ be the
nodal tail values, obtained from
\begin{equation}\label{eq:numerical-tail}
H_N=0,
\qquad
H_{i-1}=H_i+\lam b_i+2\mu a_i(q_i^*-m_h^*)-w_i u'(q_i^*),
\qquad i=N,\ldots,1.
\end{equation}
Let $q_0^*:=0$ be an auxiliary level and $d_i:=q_i^*-q_{i-1}^*$.
The derivative of $J^h_{\lam,\mu}$ with respect to $d_i$ is $-H_{i-1}$.
The KKT conditions for the increments are
\begin{equation}\label{eq:numerical-kkt}
H_{i-1}\ge0,\qquad d_i\ge0,\qquad H_{i-1}d_i=0,
\qquad i=1,\ldots,N.
\end{equation}
The increment $d_i$ corresponds to the node $p_{i-1}$; in particular,
$d_1=\barq_h(0)$. Together with primal feasibility, nonnegative
multipliers and
\[
 \lam(B_h(q^*)-x)=0,\qquad \mu(L_h(q^*)-\ell)=0,
\]
these conditions are sufficient for discrete optimality by concavity.

To assess numerical accuracy, we record
\[
 r_B:=|B_h(q^*)-x|,\qquad r_L:=|L_h(q^*)-\ell|,
\]
\[
 r_D:=\max_{0\le i\le N}(-H_i)_+,
 \qquad
 r_C:=\sum_{i=1}^N|H_{i-1}d_i|.
\]
We use $\tau=10^{-8}$ to classify a node as near-contact if
$|H_i|\le\tau$. In the figures, a cell is shaded as contact if both
endpoint tails satisfy this inequality, and as non-contact if both
exceed $\tau$; transition cells are left unshaded.

The computed budget-only optimizer $q^{x,*}$ has variance
\[
 \ell_x^h:=L_h(q^{x,*})\approx0.20274369.
\]
We use $\ell_x^h$, the discrete counterpart of the theoretical threshold
$\ell_x$, to normalize the variance bounds. The baseline case is
$\ell=0.20\ell_x^h\approx0.04054874$. In the plots we connect nodal tail
values and cell-midpoint quantile values by line segments.

\subsection{Free-boundary and complementarity structure}

\begin{figure}[H]
\centering
\includegraphics[width=0.86\textwidth]{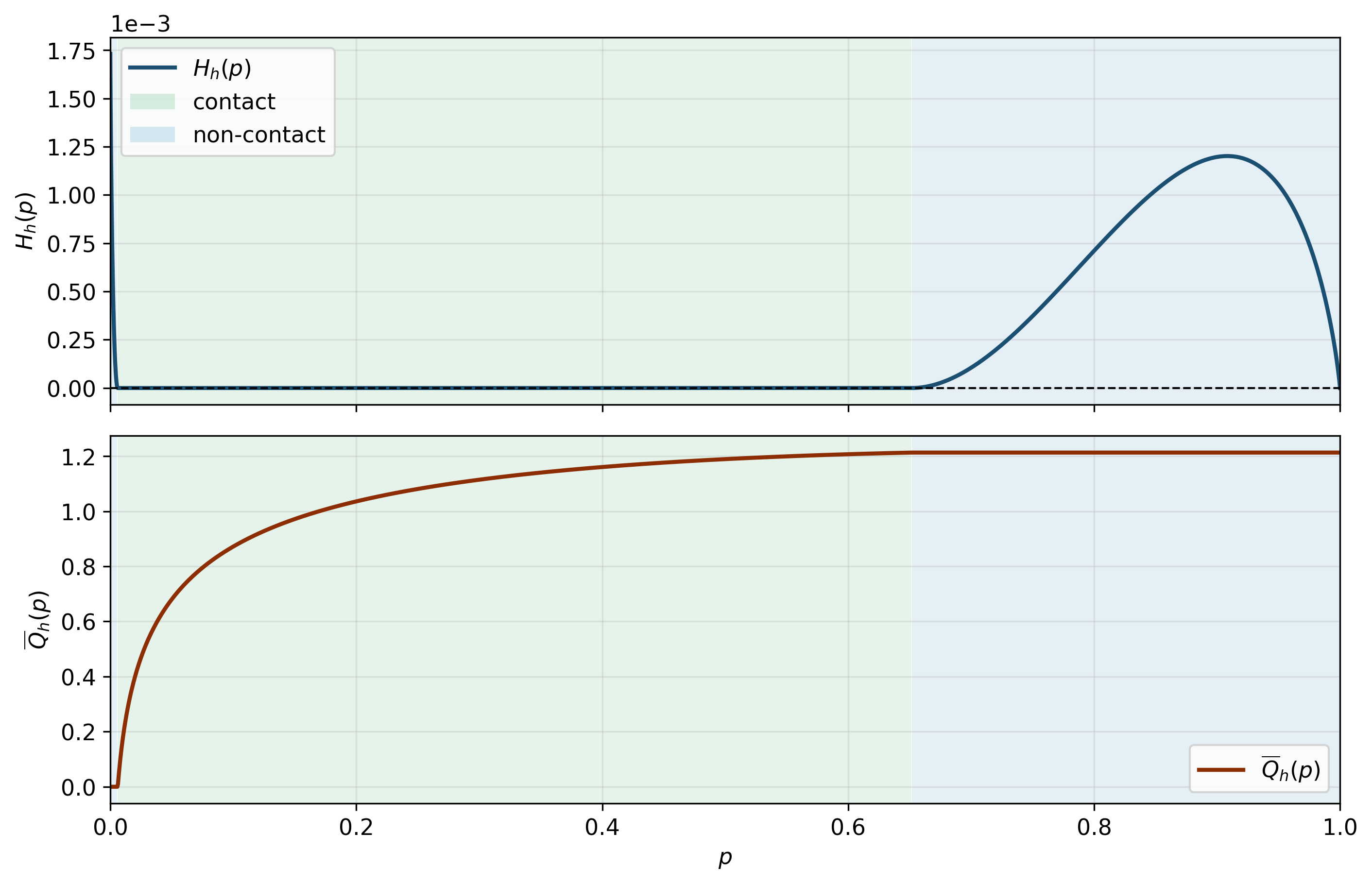}
\caption{Free-boundary and complementarity structure for
$\ell=0.20\ell_x^h$. Green shading marks numerical contact regions and blue shading marks numerical non-contact regions.}
\label{fig1}
\end{figure}

Figure~\ref{fig1} shows the free boundaries for the baseline case.
The quantile is zero up to approximately $p=0.006$, increases over the
central near-contact region, and is constant from $p\approx0.6515$ onwards.

\subsection{The numerical optimal quantile}

\begin{figure}[H]
\centering
\includegraphics[width=0.8\textwidth]{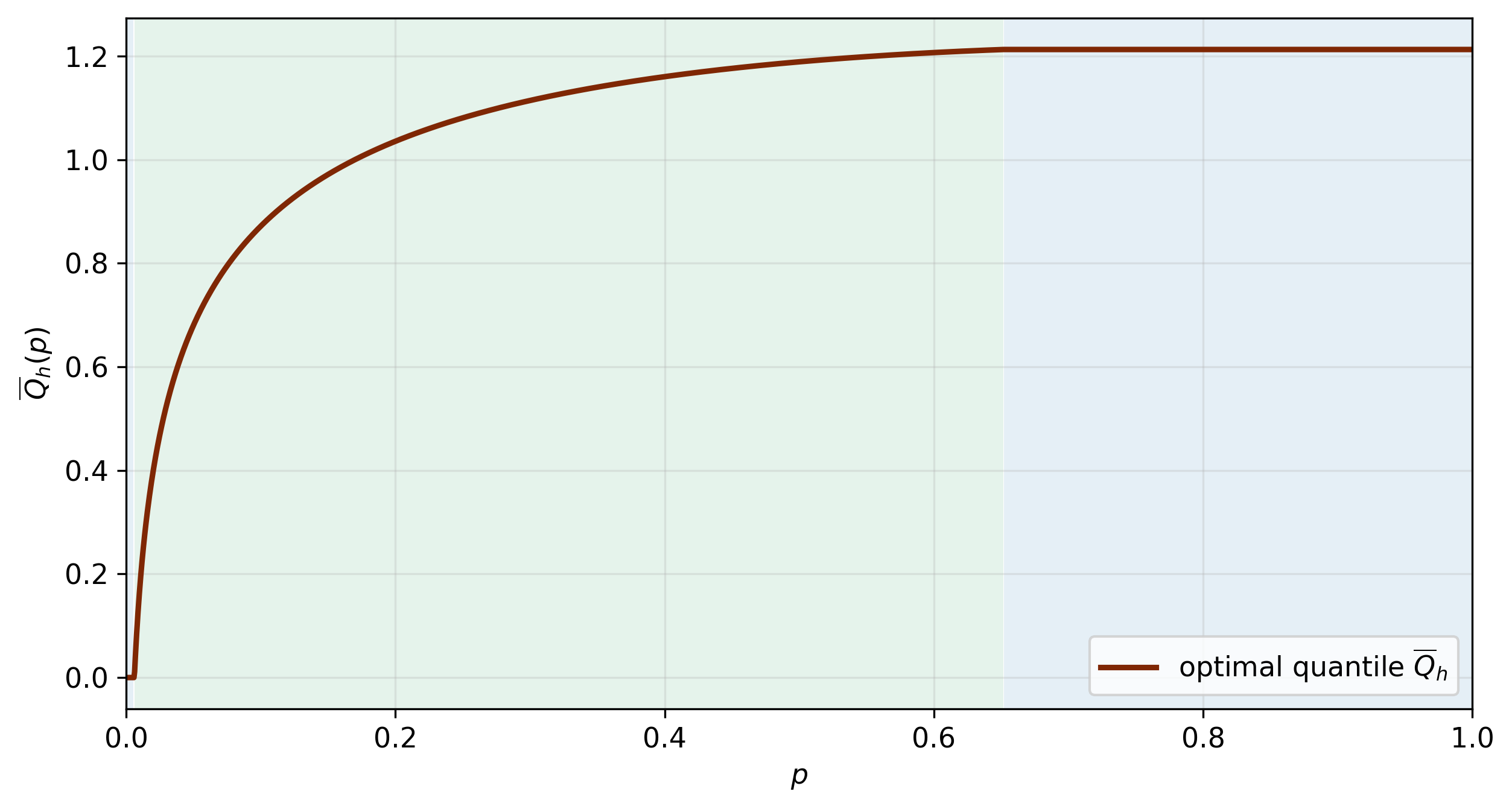}
\caption{Numerical optimal quantile for the baseline variance level.}
\label{fig2}
\end{figure}

Figure~\ref{fig2} displays the baseline quantile in more detail. In
particular, $\barq_h(0)=0$, and the upper plateau pools a range of wealth
ranks at the same terminal output.

\subsection{Numerical reconstruction of the tail function}

\begin{figure}[H]
\centering
\includegraphics[width=0.8\textwidth]{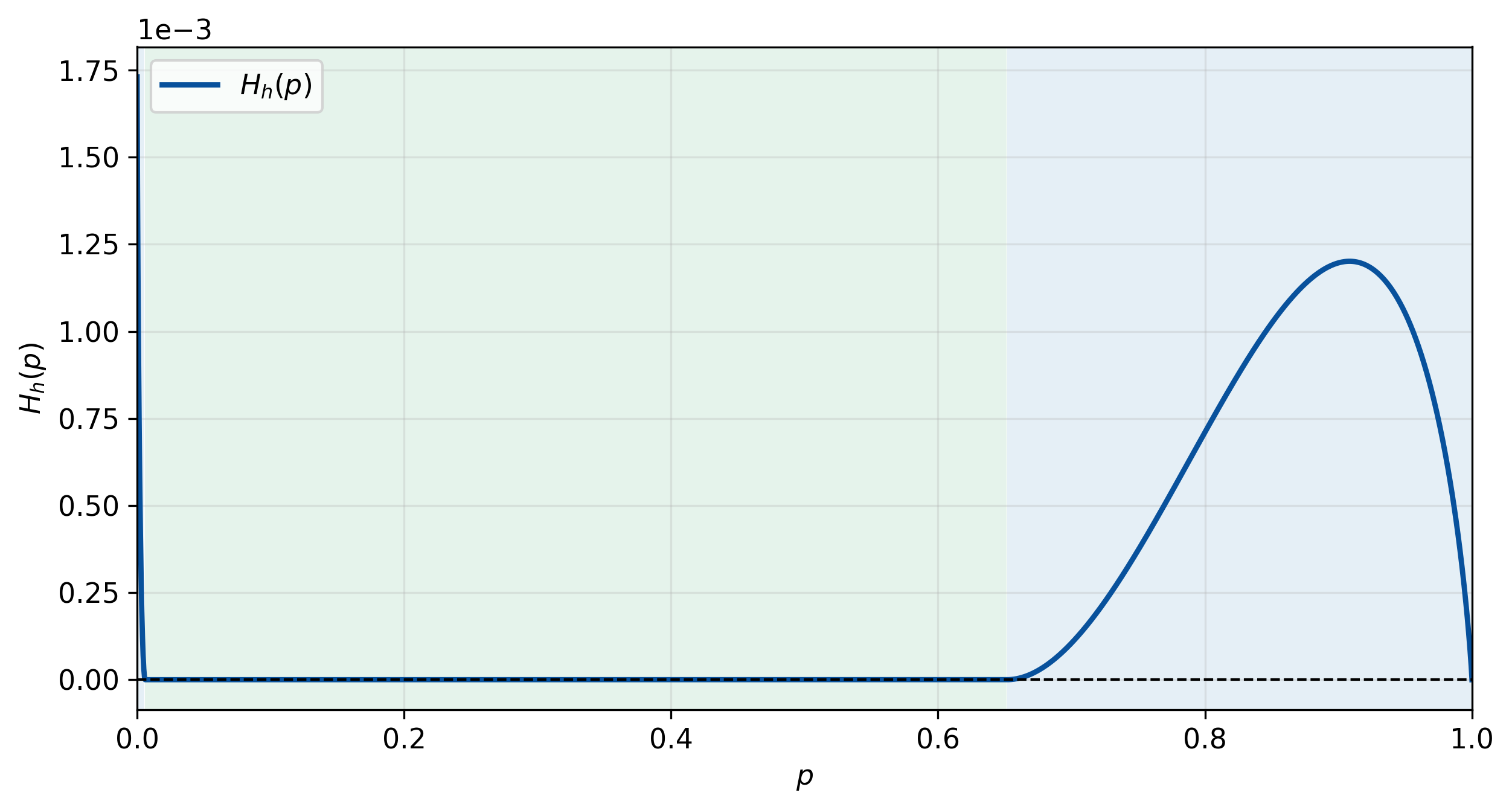}
\caption{Reconstructed discrete tail function for the baseline variance level.}
\label{fig3}
\end{figure}

Figure~\ref{fig3} displays the tail function reconstructed from
\eqref{eq:numerical-tail}. It is positive in the initial and upper
non-contact regions and numerically zero in the intermediate region.

\subsection{Sensitivity with respect to the variance tolerance}

\begin{figure}[H]
\centering
\includegraphics[width=0.85\textwidth]{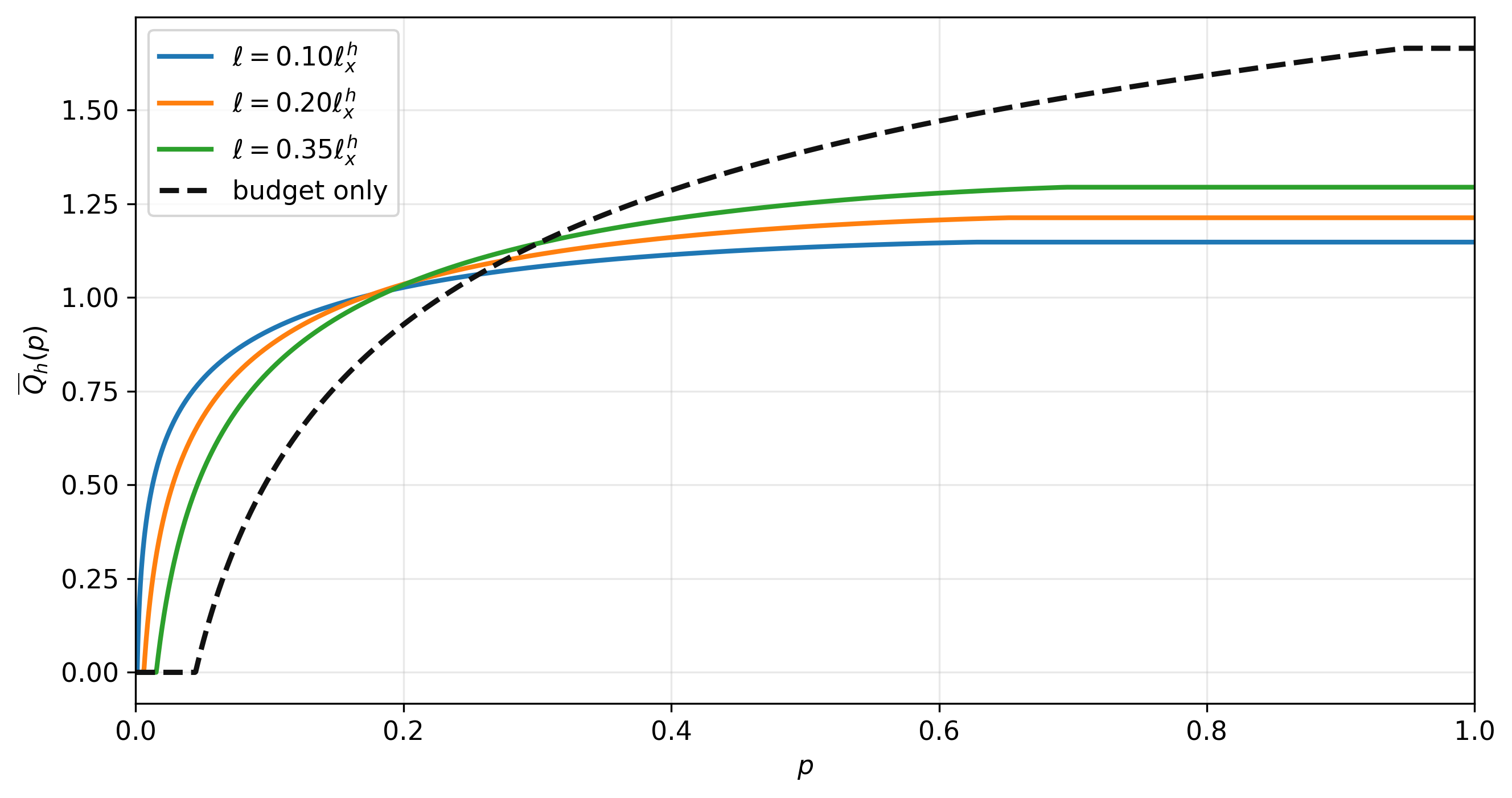}
\caption{Optimal quantiles under different variance bounds. The dashed curve is the budget-only benchmark.}
\label{fig4}
\end{figure}

Figure~\ref{fig4} compares the optimal quantiles for
$\ell\in\{0.10,0.20,0.35\}\ell_x^h$ with the budget-only benchmark. As the variance bound is relaxed, the maximum payoff increases and the initial zero-wealth region expands.

\subsection{Optimal terminal wealth across market states}

\begin{figure}[H]
\centering
\includegraphics[width=0.85\textwidth]{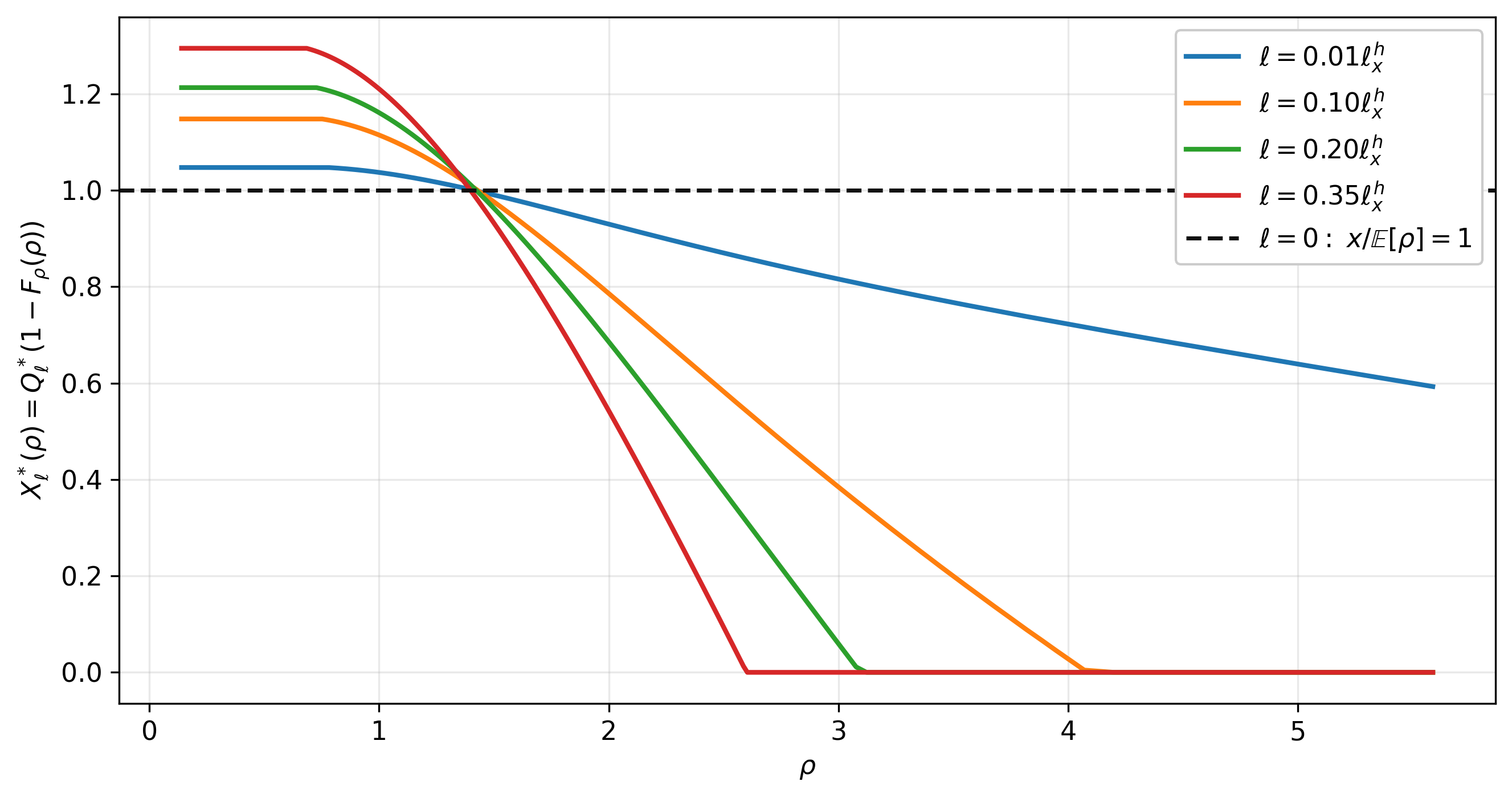}
\caption{Optimal terminal wealth as a function of the pricing kernel, for $\ell\in\{0.01,0.10,0.20,0.35\}\ell_x^h$. The central $99.98\%$ probability range of $\rho$ is displayed. The dashed line is the zero-variance benchmark $x/\BE{\rho}=1$.}
\label{fig:rho-output}
\end{figure}

Since $\rho$ has a continuous distribution, the corresponding terminal wealth can be written as
\[
 X_\ell^*(\rho)=Q_\ell^*\big(1-F_\rho(\rho)\big).
\]
Figure~\ref{fig:rho-output} plots the numerical counterpart of this
relation, $Q^*_{h,\ell}(1-F_\rho(\rho))$, for four variance bounds, where $Q^*_{h,\ell}$ denotes the computed
step quantile at tolerance $\ell$.
This  example  illustrates how a tighter variance bound can raise terminal wealth in high-pricing-kernel states at the cost of lower wealth in low-pricing-kernel states.
The performance becomes more stable with a tighter variance bound.

Since the budget binds, $\BE{\rho X_\ell^*}=x$. By Cauchy--Schwarz,
\[
\BE{\left(X_\ell^*-\frac{x}{\BE{\rho}}\right)^2}
\le \ell\left(1+\frac{\var{\rho}}{\BE{\rho}^2}\right).
\]
Thus $X_\ell^*\to x/\BE{\rho}=1$ in $L^2$ as $\ell\downarrow0$.

\subsection{Numerical diagnostics}

Table~\ref{tab:numerical-solutions} reports the computed solutions.
For all constrained cases, $r_B,r_L<10^{-12}$ and $r_D,r_C<2\times10^{-14}$.
The multiplier $\mu$ decreases as $\ell$ increases, in agreement with
the concavity of the discrete value function in the variance bound:
$\mu$ is a supergradient with respect to $\ell$.

\begin{table}[H]
\centering
\caption{Computed multipliers and moments on the fine mesh.}\vspace{10pt}
\label{tab:numerical-solutions}
\begin{tabular}{lrrrrr}
\hline
$\ell/\ell_x^h$ & $L_h(q^*)$ & $m_h^*$ & $\lam$ & $\mu$ & $U_h(q^*)$\\
\hline
Reference & 0.202744 & 1.230458 & 0.330486 & 0 & 0.687370\\
0.01 & 0.002027 & 1.022635 & 0.358133 & 2.320709 & 0.641867\\
0.10 & 0.020274 & 1.071164 & 0.339653 & 0.613982 & 0.660622\\
0.20 & 0.040549 & 1.100621 & 0.331623 & 0.360918 & 0.670108\\
0.35 & 0.070960 & 1.133691 & 0.326776 & 0.197933 & 0.678286\\
\hline
\end{tabular}
\end{table}

Table~\ref{tab:numerical-refinement} compares the solutions on three
partitions at the same absolute variance bounds. The midpoint violation
is the maximum negative part of the tail of the step quantile evaluated
at cell midpoints. Both this quantity and the $L^2$ discrepancy decrease
with refinement.

\begin{table}[H]
\centering
\caption{Grid refinement over the four constrained cases. Distances are measured against the 2177-cell solutions; maxima are over the four constrained cases.}\vspace{10pt}
\label{tab:numerical-refinement}
\begin{tabular}{rrrr}
\hline
Cells & $\ell_x^h$ & Max. $L^2$ distance & Max. midpoint violation\\
\hline
678  & 0.202749 & $2.04\times10^{-3}$ & $1.63\times10^{-5}$\\
1177 & 0.202745 & $9.39\times10^{-4}$ & $5.48\times10^{-6}$\\
2177 & 0.202744 & --- & $2.66\times10^{-6}$\\
\hline
\end{tabular}
\end{table}

\newpage


\end{document}